\pdfoutput=1
\documentclass[10pt,twocolumn,letterpaper]{article}

\PassOptionsToPackage{table}{xcolor}
\usepackage[pagenumbers]{cvpr}

\usepackage{microtype}

\usepackage{booktabs}
\usepackage{multirow}

\providecommand{\eg}{e.g.,\xspace}

\providecommand{\src}{\mathcal{A}}
\providecommand{\tgt}{\mathcal{B}}
\providecommand{\lift}{\tilde{\mathcal{B}}}
\providecommand{\frm}{\mathcal{S}}
\providecommand{\reg}{\mathcal{R}}
\providecommand{\zs}{\mathbf{z}^{\mathrm{S}}}
\providecommand{\occ}{\mathbf{O}}
\providecommand{\feat}{\mathbf{f}}
\providecommand{\vel}{\mathbf{v}}

\providecommand{\x}{\mathbf{x}}
\providecommand{\cond}{\mathbf{c}}

\definecolor{cvprblue}{rgb}{0.21,0.49,0.74}
\usepackage[pagebackref,breaklinks,colorlinks,allcolors=cvprblue]{hyperref}
\usepackage[nameinlink,capitalize]{cleveref}

\definecolor{bestcol}{HTML}{FFD9A8}
\definecolor{secondcol}{HTML}{FFF3B8}
\newcommand{\best}[1]{\cellcolor{bestcol}\textbf{#1}}
\newcommand{\second}[1]{\cellcolor{secondcol}#1}
\def\confName{CVPR}
\def\confYear{2027}

\title{Perceptually Uniform Sliders for 3D Editing}

\author{
David Serrano-Lozano$^{1,2}$ \quad
Duygu Ceylan$^{3}$ \quad
Yannick Hold-Geoffroy$^{3}$ \\
Iliyan Georgiev$^{3}$ \quad
Javier Vazquez-Corral$^{1,2, \dagger}$ \quad
Anna Fr\"{u}hst\"{u}ck$^{3,\dagger}$ \\[1ex]
$^{1}$Computer Vision Center \quad
$^{2}$Universitat Aut\`onoma de Barcelona \quad
$^{3}$Adobe Research\\}

\begin{document}

\twocolumn[{%
\renewcommand\twocolumn[1][]{#1}%
\maketitle
\centering
\captionsetup{type=figure}
\includegraphics[width=.98\linewidth]{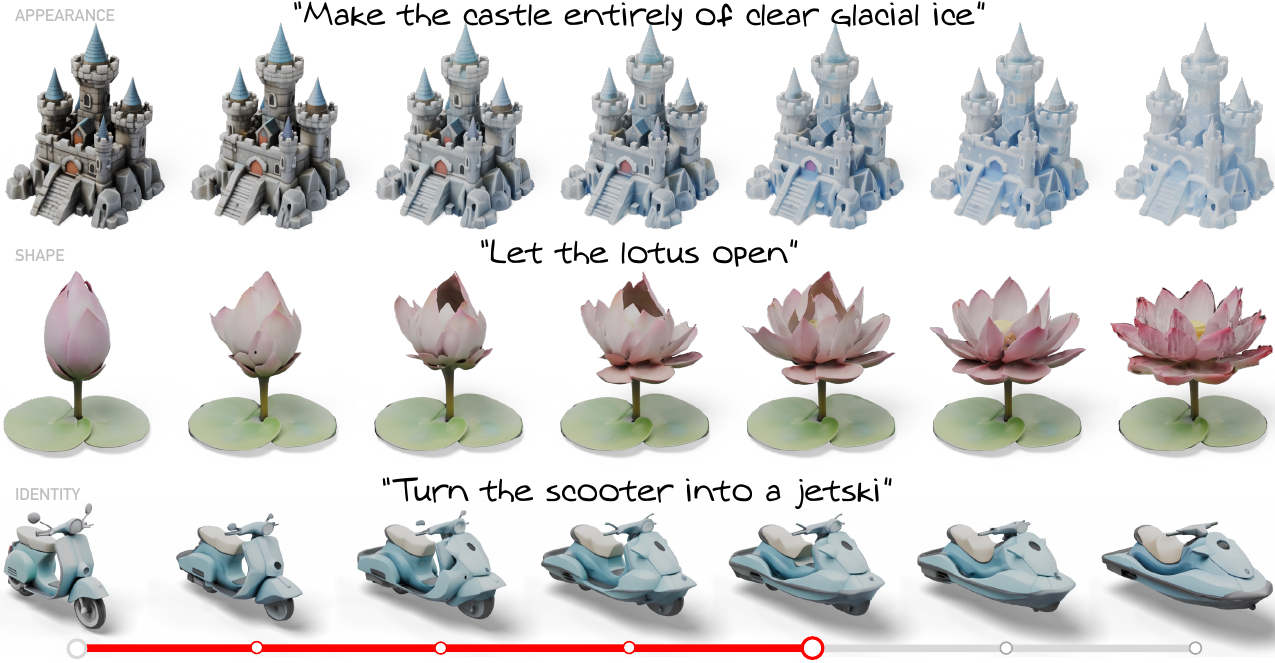}
\caption{\textbf{Our 3D slider produces perceptually uniform edit strengths.} Each row edits a 3D asset with the instruction above it. From left to right, we show the input asset, five intermediate steps and the full-strength edit, which our training-free editor obtains by lifting an edited image. Equally spaced steps along the slider produce equal amounts of perceptual change.}
\vspace{8mm}
\label{fig:teaser}
}]

{\renewcommand{\thefootnote}{\fnsymbol{footnote}}%
\footnotetext[2]{Equal advising. {\tt\small dserrano@cvc.uab.cat}}

\begin{abstract}
Instruction-based methods let users edit 3D assets from a text prompt but return a single edited asset, leaving users no control over how strongly the instruction is applied.
We present perceptually uniform sliders for 3D editing, a training-free method that turns a 3D asset and a text instruction into a continuous sequence of assets, where equal slider steps produce equal perceptual change.
Our method has two parts. First, an image-guided editor builds the maximum-strength endpoint. We lift the edited render of the asset to 3D and merge with the input, so that only the regions touched by the edit are regenerated.
Second, we recast 3D morphing as a slider rather than interpolation. Each intermediate asset is generated independently and anchored to both endpoints. Reproducing both endpoints exactly preserves object identity and removes jumps between adjacent steps. Because each intermediate asset is generated independently of its neighbors, stops can be placed at perceptually uniform intervals.
We further introduce the first benchmark for continuous 3D editing, where our sliders show improved uniformity and monotonicity over existing methods, while achieving the highest edit fidelity among compared 3D editors.
Finally, our sliders are composable, meaning several instructions can be combined, and can be easily ported to other 3D generators. \url{https://color.cvc.uab.cat/perceptual3dslider/}
\end{abstract}

\begin{figure*}[t]
    \centering
    \includegraphics[width=\linewidth]{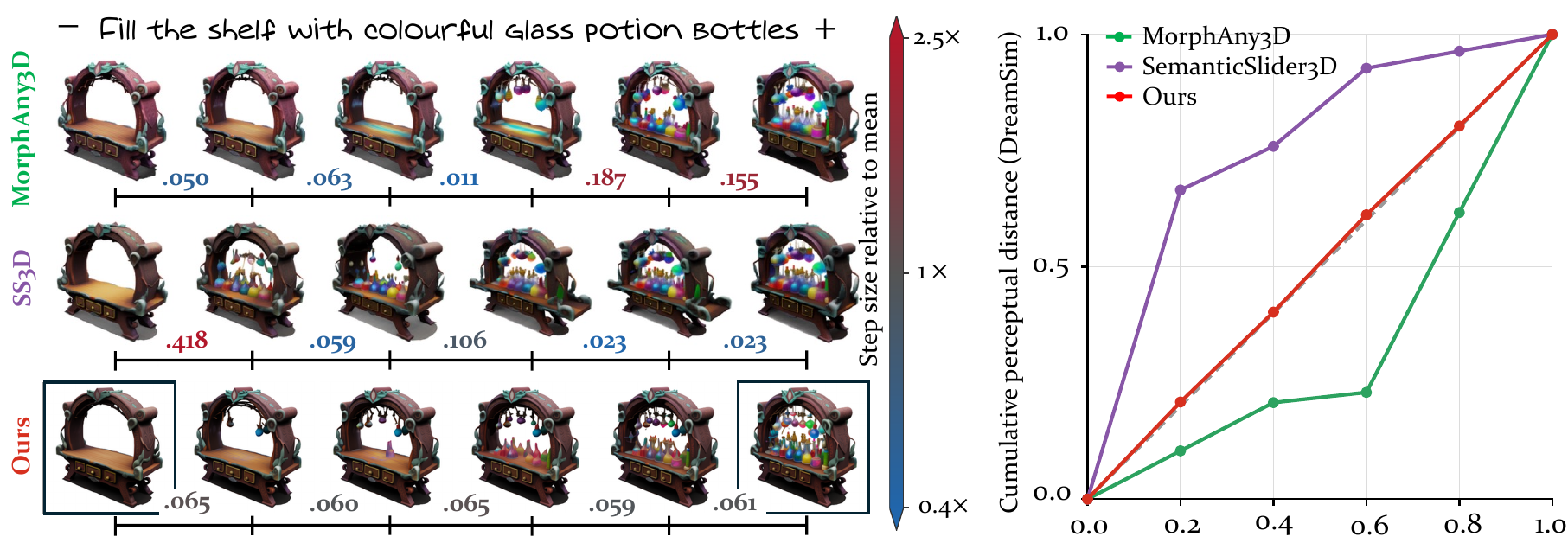}

    \vspace{-3mm}
    \caption{\textbf{Perceptual uniformity on 3D sliders.} Our 3D slider achieves close to perceptual uniformity according to DreamSim~\cite{fu2023dreamsim} (diagonal line), while MorphAny3D~\cite{sun2026morphany3d} and SemanticSlider3D (SS3D) have sudden jumps. We are able to fully reconstruct the input and edited assets (grey boxes), while the other methods change both endpoints and make undesired changes along the trajectory.}
    \label{fig:motivation}
\end{figure*}

\vspace{-5mm}
\section{Introduction}
Creating 3D content used to take hours of manual work by artists. Recent 3D generative models such as TRELLIS~\cite{xiang2025trellis} have changed this, and today anyone can turn a single image or a short text prompt into a detailed, textured asset in a few seconds. Editing these assets, however, remains difficult to control. Most existing 3D editing methods rely on the priors of pretrained 3D generators~\cite{li2026voxhammer, wu2026dide, ye2026nano3d, ma2025steer3d, xia20253deditformer, nie2026editflow3d} and are usually driven by a text instruction. An instruction such as “let the lotus open” specifies the desired change, not how far it should go.

Artists usually need finer control and prefer to adjust an edit gradually until it looks right. A natural interface is a slider that produces a sequence of assets from the original to the edited result. Such sliders have been explored extensively in image editing~\cite{parihar2026kontinuouskontext, guerrero2024texsliders, zarei2026slideredit, serrano2026unislider, jain2025adaptivesliders} but remain largely unexplored in 3D.
Following recent work on image sliders~\cite{serrano2026unislider, jain2025adaptivesliders, yang2024impus}, we argue that 3D sliders should progress smoothly and monotonically, and equal movements of the control should produce approximately equal perceptual changes, as shown in \Cref{fig:teaser}.

To build such perceptual 3D sliders, we turn to 3D morphing. Recent morphing methods~\citep{sun2026morphany3d, liu2026interp3d} generate transitions between two arbitrary assets, and a slider can be seen as a morph between an input asset and its edited version.
Transitions generated by existing methods, however, remain close to one endpoint for much of the slider and then change abruptly. Moreover, uniform interpolation in a generative model's latent space need not correspond to uniform visual change. In \cref{fig:motivation}, MorphAny3D adds most of the potion bottles in the last steps of the slider, while SemanticSlider3D adds almost all of them in the first one. Both methods also change the color and shape of the shelf, whereas our method preserves its identity and spreads the total change evenly.

In this work, we introduce perceptually uniform sliders for 3D editing, built as a slider between an input asset and an edited endpoint. We first render the input, edit the render with an image editor, and lift the edited view to 3D with TRELLIS. To retain identity outside the edited region, we align and combine the lifted asset with the input before refining the result, without any training. We then generate intermediate assets with an endpoint-anchored 3D morph, which reproduces the endpoints by construction. Because each intermediate asset can be generated independently, we can adaptively sample the morph so that the slider stops are approximately equally spaced under a perceptual distance.

Evaluating the effectiveness of a slider is not straightforward. There is no ground truth for the intermediate states, since many different transitions can be equally valid, and no benchmark exists for 3D sliders. We therefore introduce a benchmark of 3D assets and editing instructions, together with metrics that measure how well the edit follows the instruction, how well the rest of the asset is preserved, and how monotonic and uniform the transition is.

\noindent In summary, our contributions are threefold:
\begin{itemize}
    \item A training-free 3D editing method conditioned on an edited image, which combines the input asset with its lifted edited version to produce faithful and localized edits.
    \item A perceptually uniform slider for 3D assets, obtained by reframing 3D morphing so that it avoids snapping, preserves the endpoints exactly and supports adaptive sampling.
    \item A benchmark with dedicated metrics for evaluating 3D sliders. Our method improves the competing methods across different metrics for appearance and geometry on this benchmark.
\end{itemize}

\section{Related Work}
\paragraph{3D generation and editing.}
3D generation has moved from slow per-asset optimization~\cite{poole2023dreamfusion} and feed-forward reconstruction~\cite{hong2024lrm} to native 3D generators trained on large 3D datasets~\cite{zhang2023shape2vecset, zhang2024clay, xiang2025trellis, xiang2025trellis2, hunyuan2025hunyuan3d, li2025triposg, canada2026idol}. Among them, the SLat of TRELLIS~\cite{xiang2025trellis} has become a common basis for editing. Early editing methods optimized each asset to follow text or 2D edits~\cite{haque2023instructnerf2nerf, sella2023voxe}, and later ones moved editing to the latent space of 3D generators~\cite{chen2024shapeditor}. Recent methods are either training-free~\cite{li2026voxhammer, ye2026nano3d, wu2026dide, nie2026editflow3d}, sometimes requiring a 3D mask of the edited region~\cite{li2026voxhammer}, or trained on synthetic pairs of assets~\cite{xia20253deditformer, ma2025steer3d, li2026alchemy3d}. Conditioning the edit on an edited image instead of text describes the desired change more precisely~\cite{gat2026shapeup, hu2026easy3e, preintner2026threedmorph}. Unlike ShapeUP~\cite{gat2026shapeup}, our editing stage requires no training, and unlike 3DMorph~\cite{preintner2026threedmorph} and VoxHammer~\cite{li2026voxhammer}, it needs no bounding box and also edits appearance. All these methods produce a single edited asset, which in our pipeline is only the endpoint of the slider.

\vspace{-4mm}
\paragraph{Continuous editing and sliders.}
Sliders let users control the strength of an edit. In images, they are either defined per concept~\cite{gandikota2024conceptsliders, guerrero2024texsliders} or built into instruction-based editors that take a strength value~\cite{parihar2026kontinuouskontext, zarei2026slideredit}. UniSlider~\cite{serrano2026unislider} recently pointed out the importance of making sliders perceptually uniform, a principle we bring to 3D. Lifting the output of an image slider to 3D is not enough, since each step is reconstructed independently and the asset drifts along the slider. SemanticSlider3D~\cite{wang2026semanticslider3d} instead steers TRELLIS along a direction computed from contrastive edits of rendered views. This global direction suits attributes such as style or material but struggles with localized geometric changes. The asset is also regenerated at every step, so even the neutral position may differ from the input.

\vspace{-4mm}
\paragraph{Morphing and interpolation.}
Diffusion-based image morphing interpolates latents, text embeddings or attention features~\cite{zhang2024diffmorpher, he2024aid, guo2024smoothdiffusion, yang2024impus}. In 3D, classical shape interpolation relies on dense correspondences and handles geometry only~\cite{alexa2000arap, eisenberger2021neuromorph, sang2025deform}, while recent methods morph between textured assets using pretrained generators~\cite{sun2026morphany3d, liu2026interp3d}. These methods are designed for very different and arbitrary assets. For local edits, their intermediate assets snap to one of the endpoints, and even steps in the interpolation parameter do not give even visual changes. Our endpoint-anchored morph instead avoids snapping, keeps the endpoints exact and computes each intermediate asset independently, which lets us bring perceptually uniform sampling to 3D assets, as IMPUS~\cite{yang2024impus} does for images.

\section{Method}
\label{sec:method}

\begin{figure*}[t]
    \centering
    \includegraphics[width=\linewidth]{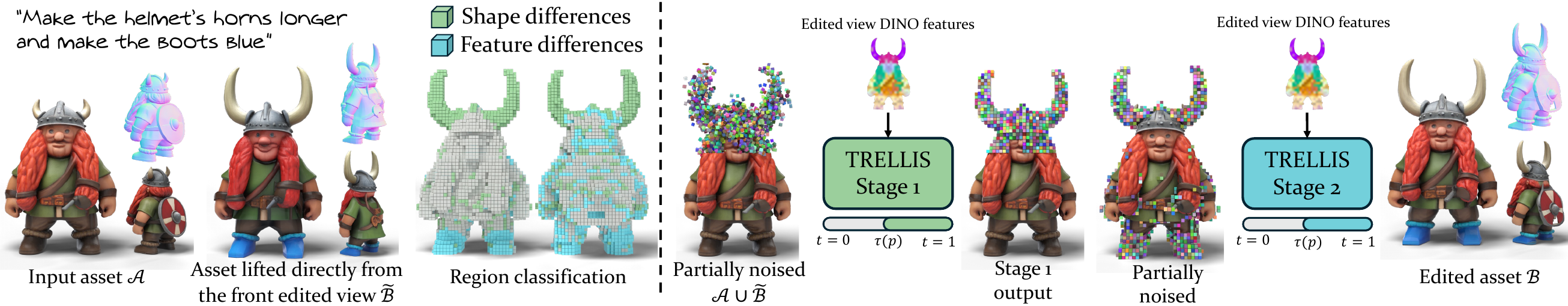}
    \vspace{-7mm}
    \caption{\textbf{Image-guided 3D editing.} We edit a render of the input asset $\src$ with an image editor and lift it to 3D with TRELLIS. The lift follows the instruction but does not preserve $\src$, so we only use it as a source of edited content. After alignment, we classify the voxels into shape (orange) and feature (blue) differences, combine both assets region by region, and partially noise the result, with more noise where the edit acts. Denoising the structure (stage 1) and the features (stage 2) gives the edited asset $\tgt$, which keeps the rest of $\src$ unchanged.}
    \vspace{-2mm}
    \label{fig:editingmethod}
\end{figure*}

\begin{figure}[t]
    \centering
    \includegraphics[width=\linewidth]{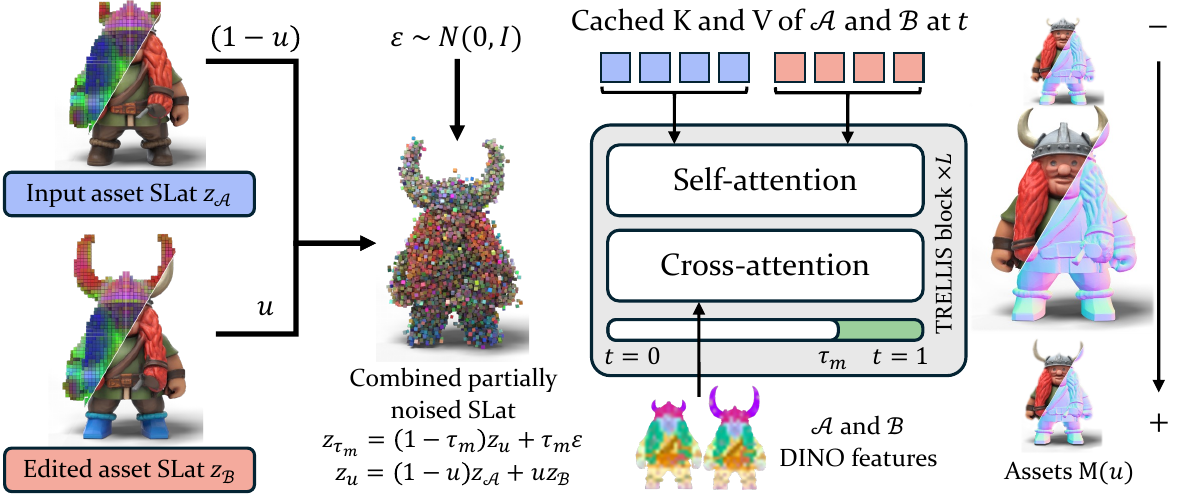}
    \vspace{-4mm}
    \caption{\textbf{Endpoint-anchored morphing.} For a morph parameter $u$, we blend the structured latents of the input asset $\src$ and the edited asset $\tgt$ with weights $1-u$ and $u$, and partially noise the blend to $\tau$. TRELLIS then denoises it with two changes. The cross-attention blends the DINOv2 features of both endpoints, and the self-attention also attends to the keys and values of $\src$ and $\tgt$, cached once along their own noising paths. The assets can be generated in any order since they depend only on the two endpoints.}
    \vspace{-4mm}
    \label{fig:morphingmethod}
\end{figure}

\subsection{Preliminaries}
\label{sec:prelim}
TRELLIS~\cite{xiang2025trellis} represents a 3D asset with a structured latent (SLat) which is a sparse set of active voxel locations $\occ$ on a $64^3$ grid together with a learned feature vector $\feat(p)$ attached to each active voxel $p\in\occ$. The locations provide a spatial scaffold for the asset, while the features encode local geometry and appearance. The SLat can be decoded into Gaussians, radiance fields or meshes. Given a conditioning image, TRELLIS generates the SLat in two stages. The \emph{stage~1 (structure)} generates a coarse latent $\zs$ on a $16^3$ grid which is decoded into the active voxel locations $\occ$. The \emph{stage~2 (feature)} then generates the feature vectors at those locations. Each stage uses a rectified flow model to generate its latent. A clean latent $\mathbf z$ is connected to Gaussian noise $\boldsymbol\epsilon$ by the path $\x_t(\mathbf z)=(1-t)\,\mathbf z+t\,\boldsymbol\epsilon$, which gives the noisy latent at time $t$, and sampling integrates the predicted velocity $\vel_\theta(\x_t,t,\cond)$ from $t=1$ to $t=0$. The condition $\cond$ is the set of DINOv2~\cite{oquab2024dinov2} tokens of an image of the asset, injected through cross-attention.

\subsection{Problem formulation}
\label{sec:formulation}

Let $\src$ be an input asset and $c$ a text instruction describing a desired edit. We seek a slider $\frm(s)$, parameterized by the edit strength $s\in[0,1]$, that starts from $\src$ and progresses towards an edited asset $\tgt$. A useful slider should satisfy several properties. (i)~\emph{Endpoint fidelity}: the neutral and maximum-strength positions should reproduce the input and edited assets, $\frm(0)=\src$ and $\frm(1)=\tgt$. (ii)~\emph{Preservation}: content outside the intended edit should remain as close as possible to $\src$. (iii)~\emph{Validity}: every $\frm(s)$ should remain visually and geometrically plausible. (iv)~\emph{Perceptual uniformity}: equally spaced slider positions should produce approximately equal amounts of perceptual change, $d(\frm(s),\frm(s+\Delta))\approx\Delta\,d(\src,\tgt)$ for a perceptual distance $d$ (DreamSim~\cite{fu2023dreamsim} in our experiments).

We approach the problem in two training-free stages. First, we construct $\tgt$ using an image-guided 3D editor that aims to preserve the unchanged parts of $\src$ (\cref{sec:editing}). Second, we generate intermediate assets $\frm(s)$ with an endpoint-anchored morph that adaptively selects slider stops to improve their perceptual spacing (\cref{sec:morph}). Both stages take whatever the edit does not touch from the input rather than generating it anew. Applying existing 3D morphing methods~\cite{sun2026morphany3d,liu2026interp3d} to this setting presents several challenges (see \cref{fig:qualitative_pyramid}). They generate the whole asset along the transition, including the endpoints, so unrelated parts drift (breaking i, ii). When the desired edit is localized, a transition can also remain close to either endpoint before changing abruptly, or produce implausible intermediate assets (breaking iii). More generally, evenly spaced interpolation parameters need not produce evenly spaced perceptual changes (breaking iv).
\subsection{Image-guided 3D editing}
\label{sec:editing}
To obtain an endpoint $\tgt$ that follows the instruction while retaining the identity of $\src$, we render $\src$ from a view $v_0$ to obtain an image $I_0$ and edit it with an off-the-shelf image editor following $c$, which gives $\tilde I_0$.
We lift $\tilde I_0$ to a 3D asset $\lift$ with TRELLIS. Although the lift reflects the edited view, it is generated anew and may differ from $\src$. \Cref{fig:editingmethod} (left) shows an example in which the lifted edit removes the shield on the viking's back. We therefore use it as a source of edited content rather than directly as the endpoint. We first align $\lift$ to $\src$ using a similarity transform estimated from their renders and voxels. We compare $\tilde I_0$ with $I_0$ to identify pixels whose silhouette changes and pixels whose color changes. We project these differences into 3D along camera rays and classify voxels into three regions. The \emph{shape region} contains parts added or removed by the aligned lift along rays with silhouette changes. The \emph{color region} contains visible voxels associated with color changes, together with hidden voxels judged to belong to the same material as the edited visible ones, so that the edit also reaches the sides the view does not show. The \emph{preserved region} contains the remaining voxels.

Simply combining regions from $\src$ and $\lift$ can leave inconsistencies at their boundaries. We therefore refine the combined latents using an SDEdit-style procedure~\cite{meng2022sdedit}, conditioned on the DINOv2 features of $\tilde I_0$. Rather than applying one noise level everywhere, we assign noise levels spatially. Regions that need more change, i.e., the shape and color regions, receive more noise than the preserved region, as detailed below. This gives the model greater freedom in edited regions while keeping the result closer to the initialization elsewhere. Let $\mathbf{z_0}$ denote the initialized latent for the current TRELLIS stage, and let $x_t(\mathbf{z_0})$ be its noised version. During denoising, a voxel follows this noising path until the flow time reaches its assigned noise level. It is then updated by the learned velocity field. For a step from $t$ to $t' < t$, we write
\begin{equation}
\x_{t'} = \mathbf m_{t'} \odot \big(\x_t - (t-t')\,\vel_\theta(\x_t,t,\tilde\cond_0)\big) + (1-\mathbf m_{t'}) \odot \x_{t'}(\mathbf z_0),
\label{eq:release}
\end{equation}
where $\mathbf m_{t'}(p)=\mathbf{1}[t'\le\tau(p)]$ selects the locations $p$ whose assigned noise level $\tau(p)$ has been reached, and $\odot$ denotes element-wise multiplication. Locations
not yet selected follow their initial noising paths and provide
context for the regions being regenerated.

Both TRELLIS stages build the latent they refine with the same rule. The region classification gives every location $p$ two values: a source mask $\alpha(p)\in\{0,1\}$, which selects the asset its latent starts from, and a noise level $\tau(p)$.
The initial latent mixes the two assets,
\begin{equation}
  \mathbf z_0 = \alpha\odot\mathbf z_{\tilde\tgt} + (1-\alpha)\odot\mathbf z_{\src},
  \label{eq:mix}
\end{equation}
and \cref{eq:release} refines it with these noise levels. The noise level follows where the edit acts, $\tau$ is high in the shape and color regions and low in the preserved region, which therefore stays close to $\src$ and only blends with the edited parts. The source mask follows where the lift shows the new content. $\alpha=1$ in the shape region, in the visible part of the color region and, for recolors, on hidden voxels near the surface of $\tilde\tgt$ whose color the lift changes. The remaining hidden voxels of the color region therefore start from $\src$ with high noise, and the model repaints them to match the visible side. In the structure stage, the rule acts on the cells of $\zs$, cells that overlap the shape region start from $\tilde\tgt$ with high noise, so the model decides the new voxels, and all other cells start from $\src$ with low noise. This stage runs only if the shape region is not empty. In the feature stage, the rule acts on the voxels that the structure stage produces, each taking the features of the nearest voxel of $\src$ or $\tilde\tgt$.

\subsection{Morphing as uniform sliders}
\label{sec:morph}
Given $\src$ and $\tgt$, we generate intermediate assets with an endpoint-anchored morph, which avoids the issues of existing morphing methods discussed in \cref{sec:formulation}. Unlike MorphAny3D~\cite{sun2026morphany3d}, it does not regenerate the entire asset or depend on previous frames. We then choose positions along this morph so that consecutive slider stops are perceptually equidistant. We denote the raw morph by $M(u)$, where $u \in [0,1]$, and the user-facing slider by $S(s) = M(\phi(s))$, where $\phi$ maps slider positions to morph parameters.

\vspace{-4mm}
\paragraph{Anchored frames.}
For a morph parameter $u$, we initialize each TRELLIS stage from a blend of the corresponding endpoint latents:
\begin{equation}
\mathbf z_u = (1-u)\,\mathbf z_{\src} + u\,\mathbf z_{\tgt}.
\end{equation}
We partially noise this latent and denoise it with TRELLIS, using
noise levels $\tau_m=0.8$ for the structure stage and $\tau_m=0.7$ for the
feature stage.

To limit changes outside the edit, we define a region $\reg$ from locations where the endpoint occupancy or features differ, dilated by two voxels. During denoising, latent locations outside $\reg$ follow the input asset's noising path, as in \cref{eq:release}, while locations inside $\reg$ are regenerated. For appearance-only edits with unchanged voxel structure, we regenerate only the feature stage.

\vspace{-4mm}
\paragraph{Endpoint-anchored attention.}
As in current 3D morphing methods~\cite{sun2026morphany3d, liu2026interp3d}, the cross-attention blends the conditions of $\src$ and $\tgt$. However, instead of attending to the previous frame, the self-attention attends to the endpoints themselves:
\begin{equation}
  \mathrm{SA}_u(\x)=(1-w)\,\mathrm{SA}(\x)+w\big[(1-u)\,\mathrm{SA}_{\src}(\x)+u\,\mathrm{SA}_{\tgt}(\x)\big].
  \label{eq:eaa}
\end{equation}
Here $\mathrm{SA}_{\src}$ uses keys and values recorded once along $\src$'s own noising path (likewise for $\tgt$), and $w=0.2$. Near the ends, the velocity is pulled towards the endpoint latents. Frames use shared noise and do not depend on previously generated intermediate frames. Consequently, with the remaining sampling choices fixed, they can be evaluated independently and in any order.

\vspace{-4mm}
\paragraph{Perceptually uniform stops.}
Equal increments in the morph parameter $u$ can produce uneven
visual changes. We therefore select morph parameters corresponding to
equally spaced user-facing slider positions $s_i = i/(G-1)$, for $i=0,\ldots,G-1$, following the adaptive sampling strategy of UniSlider~\cite{serrano2026unislider}. We render generated frames from a view centered on the region where $\src$ and $\tgt$ differ most and estimate a perceptual progress score for each frame using distance $d$.
We fit a monotone PCHIP interpolant to the sampled relationship
between the morph parameter $u$ and perceptual progress. We then invert this interpolant to select the morph parameter $u_i$ for an evenly spaced progress target $s_i$. Each newly generated frame refines the interpolant, and the process continues until we obtain $G$ stops. At each stop, the user-facing slider returns $S(s_i) = M(u_i)$. This procedure aims to reduce unevenness under the selected
perceptual measure and view.

\begin{table*}[t]
\centering
\footnotesize
\caption{\textbf{3D slider quantitative comparison.} All metrics are averaged over all the samples of our benchmark. Shading marks the \colorbox{bestcol}{\textbf{best}} and \colorbox{secondcol}{second-best} method. $\bigstar$ and $\equiv$ give the percentage of pairwise comparisons won in the user study for overall quality and for uniformity.}
\vspace{-2mm}
\setlength{\tabcolsep}{2.4pt}
\resizebox{\textwidth}{!}{%
\begin{tabular}{l c cc cc cc c c cc cc c cc}
\toprule
& \multicolumn{7}{c}{\textbf{Appearance (renders)}} & \multicolumn{7}{c}{\textbf{Geometry (meshes)}} & \multicolumn{2}{c}{}\\
\cmidrule(lr){2-8} \cmidrule(lr){9-15}
& \multicolumn{1}{c}{\textbf{Endpoint}} & \multicolumn{2}{c}{\textbf{Quality}} & \multicolumn{2}{c}{\textbf{Monotonicity}} & \multicolumn{2}{c}{\textbf{Uniformity}} & \multicolumn{1}{c}{\textbf{Endpoint}} & \multicolumn{1}{c}{\textbf{Quality}} & \multicolumn{2}{c}{\textbf{Monotonicity}} & \multicolumn{2}{c}{\textbf{Uniformity}} & \multicolumn{1}{c}{\textbf{Static}} & \multicolumn{2}{c}{\textbf{User study}} \\
\cmidrule(lr){2-2} \cmidrule(lr){3-4} \cmidrule(lr){5-6} \cmidrule(lr){7-8} \cmidrule(lr){9-9} \cmidrule(lr){10-10} \cmidrule(lr){11-12} \cmidrule(lr){13-14} \cmidrule(lr){15-15} \cmidrule(lr){16-17}
\textbf{Method} & Gap$\downarrow$ & Clean$\uparrow$ & Brk\%$\downarrow$ & $\mathcal{V}_{\text{VQA}}$$\downarrow$ & $\mathcal{V}_{\text{LP}}$$\downarrow$ & CV$_{\text{DS}}$$\downarrow$ & CV$_{\text{LP}}$$\downarrow$ & Gap$\downarrow$ & Flt\%$\downarrow$ & $\mathcal{V}_{\text{CD}}$$\downarrow$ & Path$\downarrow$ & CV$_{\text{CD}}$$\downarrow$ & CV$_{\text{max}}$$\downarrow$ & Drift$\downarrow$ & $\bigstar\uparrow$ & $\equiv\uparrow$ \\
\midrule
SLat lerp & \best{0.000} & 0.714 & 26.8 & \second{0.045} & \second{0.070} & 0.774 & 0.727 & \best{0.0} & 0.16 & \second{0.071} & \second{1.82} & 0.913 & 0.351 & \best{1.7} & 49.9 & 48.2 \\
IMPUS~\cite{yang2024impus} $+$ Lift & 0.185 & 0.659 & 48.2 & 0.142 & 0.243 & 0.763 & 0.781 & 25.9 & 0.37 & 0.263 & 4.96 & 1.580 & 0.632 & 45.3 & 15.2 & 19.2 \\
UniSlider~\cite{serrano2026unislider} $+$ Lift & \second{0.094} & 0.873 & 7.8 & 0.111 & 0.168 & \second{0.551} & \second{0.591} & \second{15.2} & 0.17 & 0.254 & 5.14 & 0.917 & 0.389 & 7.0 & \second{59.6} & \second{64.1} \\
SemanticSlider3D~\cite{wang2026semanticslider3d} & 0.113 & 0.876 & 8.7 & 0.080 & 0.119 & 0.674 & 0.691 & 23.4 & 0.20 & 0.259 & 4.06 & \second{0.841} & \second{0.348} & 21.5 & 43.9 & 38.1 \\
Interp3D~\cite{liu2026interp3d} & 0.148 & \second{0.915} & 5.1 & 0.049 & 0.139 & 0.793 & 0.901 & 33.5 & 0.22 & 0.241 & 4.96 & 1.118 & 0.404 & 40.5 & 39.4 & 39.3 \\
MorphAny3D~\cite{sun2026morphany3d} & 0.148 & 0.904 & \second{4.2} & 0.049 & 0.086 & 0.789 & 0.908 & 32.0 & \second{0.14} & 0.113 & 2.89 & 1.210 & 0.438 & 22.9 & 56.0 & 51.9 \\
\textbf{Ours} & \best{0.000} & \best{0.925} & \best{4.0} & \best{0.037} & \best{0.014} & \best{0.424} & \best{0.495} & \best{0.0} & \best{0.08} & \best{0.017} & \best{1.36} & \best{0.793} & \best{0.343} & \second{2.5} & \best{85.9} & \best{89.2} \\
\midrule
Previous-frame attn. & 0.000 & 0.760 & 22.2 & 0.066 & 0.118 & 0.747 & 0.725 & 0.0 & 0.26 & 0.136 & 2.73 & 1.128 & 0.436 & 19.5 & -- & -- \\
\quad + endpoint attn. & 0.000 & 0.794 & 19.9 & 0.056 & 0.125 & 0.720 & 0.703 & 0.0 & 0.23 & 0.129 & 2.58 & 1.081 & 0.420 & 18.7 & -- & -- \\
\quad + blended init. & 0.000 & 0.921 & 4.0 & 0.041 & 0.015 & 0.688 & 0.653 & 0.0 & 0.08 & 0.019 & 1.38 & 0.980 & 0.403 & 2.8 & -- & -- \\
\bottomrule
\end{tabular}}
\vspace{-2mm}
\label{tab:sliderbenchmark_fixed}
\end{table*}
\begin{figure*}
    \centering
    \includegraphics[width=\linewidth]{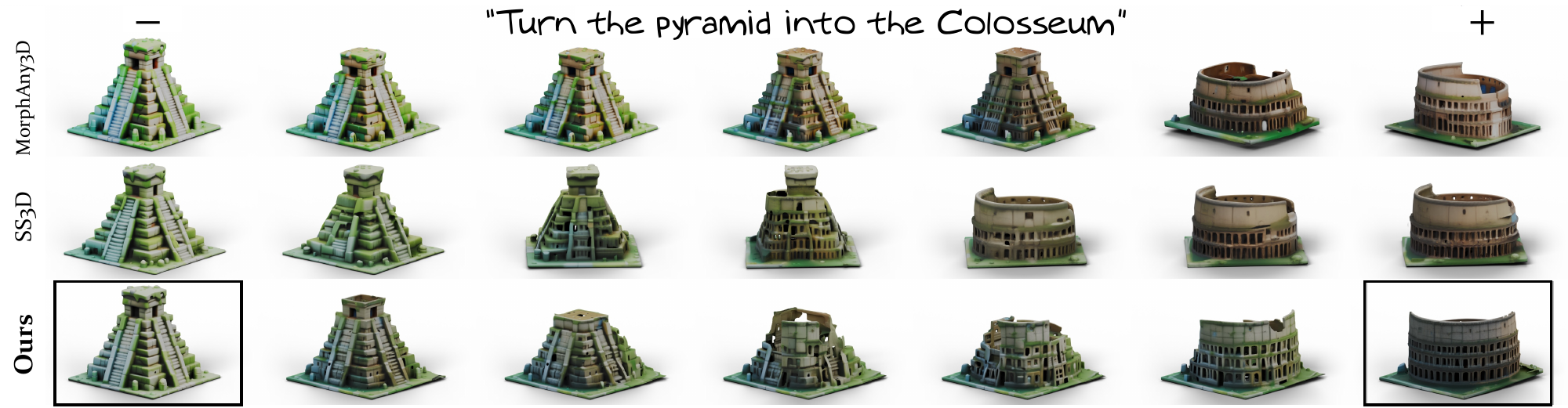}
    \vspace{-5mm}
    \caption{\textbf{Qualitative comparison.} We compare our method with MorphAny3D~\cite{sun2026morphany3d} and SemanticSlider3D~\cite{wang2026semanticslider3d} on transforming a pyramid into the Colosseum. All three methods interpolate between the same framed endpoints, the input asset and the asset edited with our method. Our slider produces higher-quality intermediate assets at more evenly spaced steps. It also reproduces both endpoints exactly (MSE of $0$), whereas the other two methods lose the green colour of the input and completely change the shape of the edited asset.}
    \label{fig:qualitative_pyramid}
    \vspace{3mm}
    \includegraphics[width=.95\linewidth]{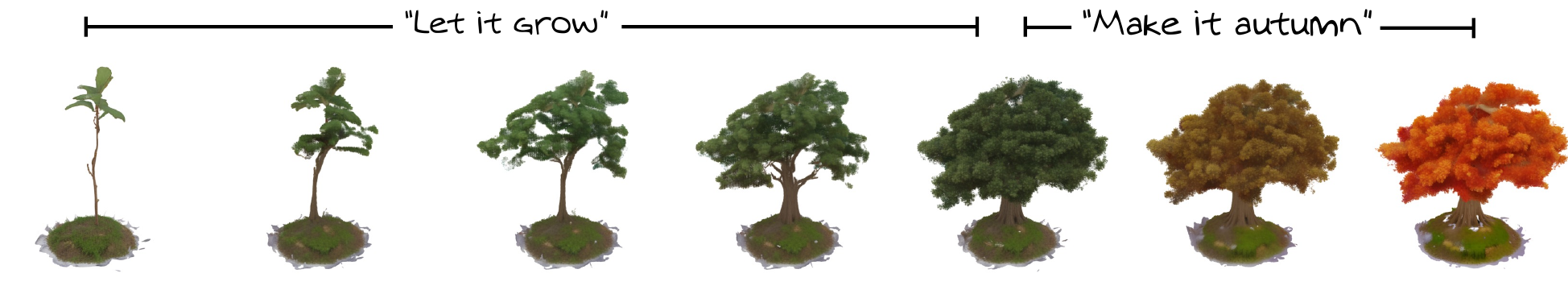}
    \vspace{-3mm}
    \caption{\textbf{Cascading two text instructions.} The slider first follows ``Let it grow'' from a sapling to a full tree, and then ``Make it autumn''. Each instruction edits the result of the previous one, and our morph joins consecutive assets. As the morph reproduces its endpoints exactly, the two segments meet without a jump, which lets the user shape the path of the slider and not only its end.}
    \vspace{-4mm}
    \label{fig:concatenating}
\end{figure*}

\begin{table*}[t]
\centering
\footnotesize
\caption{\textbf{Image-guided 3D editing} on our benchmark and on BenchUp~\cite{gat2026shapeup}, with the \colorbox{bestcol}{\textbf{best}} and \colorbox{secondcol}{second-best} mean per column.}
\vspace{-1mm}
\setlength{\tabcolsep}{2.4pt}
\resizebox{\textwidth}{!}{%
\begin{tabular}{l cc ccc ccc cc ccc cc}
\toprule
& \multicolumn{10}{c}{\textbf{Our benchmark}} & \multicolumn{5}{c}{\textbf{BenchUp}~\cite{gat2026shapeup}} \\
\cmidrule(lr){2-11} \cmidrule(lr){12-16}
& \multicolumn{5}{c}{\textbf{Edit fidelity}} & \multicolumn{5}{c}{\textbf{Identity preservation}} & \multicolumn{3}{c}{\textbf{Condition alignment}} & \multicolumn{2}{c}{\textbf{Occluded fidelity}} \\
\cmidrule(lr){2-6} \cmidrule(lr){7-11} \cmidrule(lr){12-14} \cmidrule(lr){15-16}
& \multicolumn{2}{c}{\textbf{Appearance}} & \multicolumn{3}{c}{\textbf{Geometry}} & \multicolumn{3}{c}{\textbf{Appearance}} & \multicolumn{2}{c}{\textbf{Geometry}} & \multicolumn{5}{c}{} \\
\cmidrule(lr){2-3} \cmidrule(lr){4-6} \cmidrule(lr){7-9} \cmidrule(lr){10-11}
\textbf{Method} & VQA$_{\text{edit}}$$\uparrow$ & LPIPS$_{E}$$\downarrow$ & VQA$_{\text{clay}}$$\uparrow$ & IoU$_{E}$$\uparrow$ & $\delta_{E}$$\uparrow$ & VQA$_{\text{pres}}$$\uparrow$ & VQA$_{\text{col}}$$\downarrow$ & LPIPS$_{\text{pres}}$$\downarrow$ & CD$_{\text{pres}}$$\downarrow$ & NC$_{\text{pres}}$$\uparrow$ & I$_{\text{CLIP}}$$\uparrow$ & I$_{\text{DINO}}$$\uparrow$ & Dir$_{\text{CLIP}}$$\uparrow$ & I$_{\text{CLIP}}$$\uparrow$ & I$_{\text{DINO}}$$\uparrow$ \\
\midrule
Source $\src$ (no edit) & 0.000 & 0.643 & 0.001 & 0.506 & 0.239 & 0.781 & 0.001 & 0.014 & 0.00 & 1.000 & 0.926 & 0.822 & 0.201 & 0.953 & 0.906 \\
Direct lift & 0.572 & 0.560 & 0.386 & 0.615 & 0.289 & 0.694 & 0.060 & 0.493 & 20.98 & 0.777 & 0.946 & 0.890 & 0.572 & 0.890 & 0.720 \\
\midrule
3DEditFormer~\cite{xia20253deditformer} & \second{0.591} & \second{0.537} & \second{0.245} & 0.589 & \second{0.286} & \second{0.692} & \second{0.072} & 0.396 & 8.52 & 0.889 & 0.908 & 0.849 & 0.441 & 0.877 & 0.736 \\
EditP23~\cite{bar2025editp23} & 0.343 & 0.603 & 0.085 & 0.522 & 0.250 & 0.627 & 0.155 & 0.417 & 10.13 & 0.849 & 0.917 & 0.851 & 0.455 & 0.880 & 0.748 \\
Nano3D~\cite{ye2026nano3d} & 0.280 & 0.619 & 0.146 & 0.533 & 0.247 & 0.685 & 0.099 & 0.322 & \best{2.68} & 0.888 & 0.934 & 0.853 & 0.409 & \second{0.932} & 0.796 \\
ShapeUP~\cite{gat2026shapeup} & 0.463 & 0.618 & 0.196 & 0.521 & 0.239 & 0.612 & 0.151 & 0.428 & 15.92 & 0.836 & \second{0.943} & \best{0.915} & \second{0.520} & 0.928 & \best{0.878} \\
VoxHammer~\cite{li2026voxhammer} & 0.525 & 0.557 & 0.165 & \second{0.593} & 0.285 & 0.679 & 0.094 & \best{0.307} & 4.02 & \best{0.932} & 0.937 & 0.867 & 0.443 & 0.917 & 0.789 \\
\textbf{Ours} & \best{0.618} & \best{0.520} & \best{0.336} & \best{0.675} & \best{0.315} & \best{0.712} & \best{0.071} & \second{0.321} & \second{3.66} & \second{0.904} & \best{0.944} & \second{0.885} & \best{0.547} & \best{0.934} & \second{0.803} \\
\bottomrule
\end{tabular}}
\label{tab:imagecondition3d_fixed}
\end{table*}

\begin{figure}[t]
    \centering
    \includegraphics[width=\linewidth]{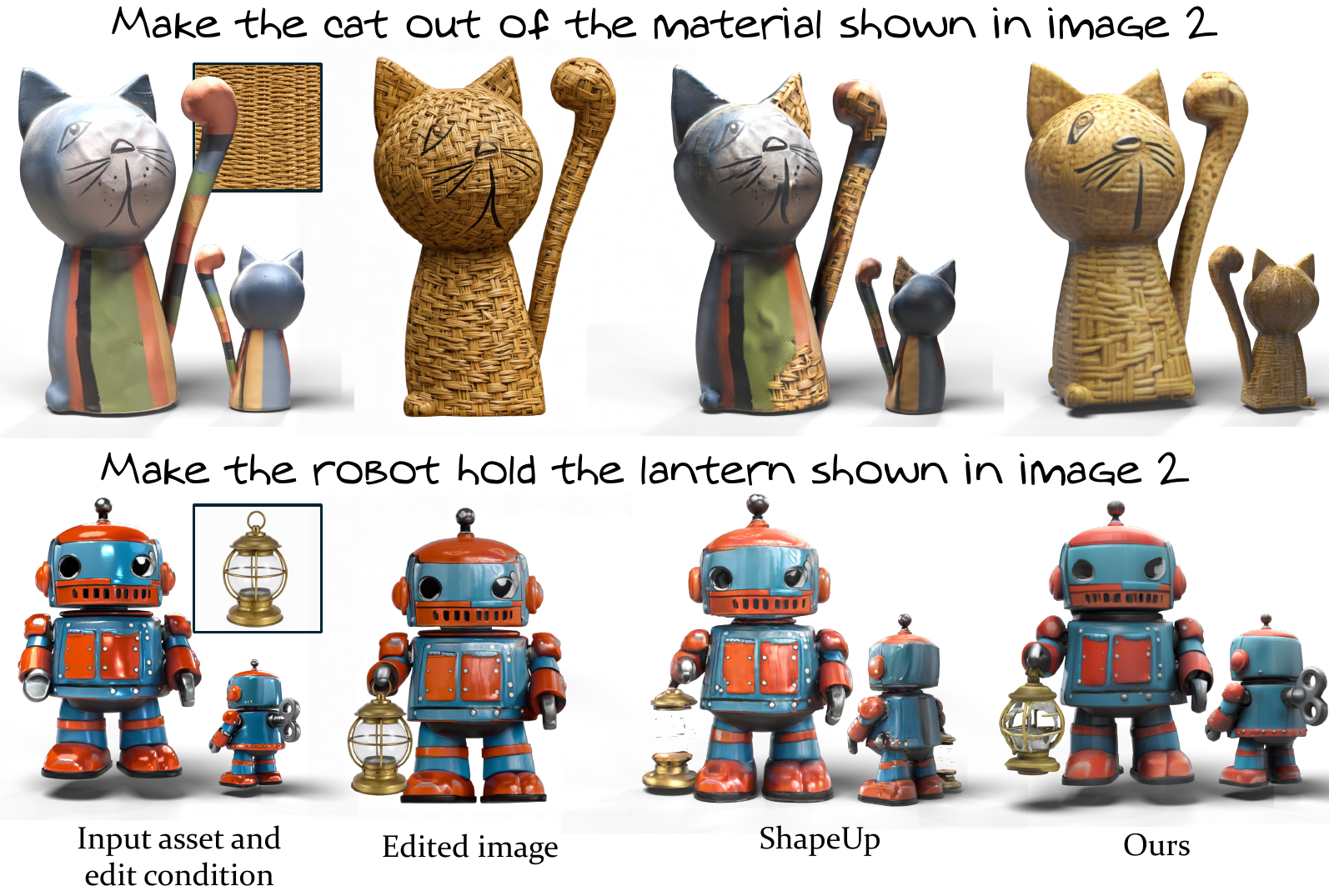}
    \vspace{-4mm}
    \caption{\textbf{Editing capabilities of our approach on two assets from the BenchUp~\cite{gat2026shapeup} benchmark.} By editing a rendered view with an image editor and lifting it with our anchored regeneration, we can specify the material of an asset (top) or an object to add to it (bottom), while the rest of the asset is preserved.}
    \vspace{-4mm}
    \label{fig:editing_benchup}
\end{figure}

\section{Benchmark}
\label{sec:benchmark}

No benchmark measures continuous 3D editing, so we build one on real assets and use it to evaluate both the slider and the editor. We collect 100 real, openly licensed assets from Google Scanned Objects~\cite{downs2022gso} and Poly Haven~\cite{polyhaven}. We remove every asset that appears in TRELLIS's training set~\cite{xiang2025trellis}. The assets cover nine categories: creatures, props, toys, tools, plants, vehicles, food, characters and buildings. Each asset receives one or two edits, 190 in total, in four types:
\emph{appearance} (color, material, pattern or ageing, with the shape unchanged),
\emph{geometry} (a continuous deformation of an existing part, \eg a longer horn),
\emph{addition} (a new part, \eg wings or a hat), and
\emph{identity} (a related object or species in the same pose, \eg a lion into a tiger). An edit consists of a one-sentence instruction that states what changes and what must stay unchanged.

We evaluate the sliders on renders from eight fixed views (appearance) and on the decoded meshes (geometry), combining standard metrics with a VLM judge (Qwen3-VL-8B~\cite{bai2025qwen3vl}). \emph{Endpoint} Gap is the distance from the first and last frames to $\src$ and $\tgt$, in DreamSim and Chamfer distance (CD). \emph{Quality} uses the VLM probability that a frame is a single, well-formed object (Clean), the share of frames with Clean below 0.5 (Brk) and the share of floating fragments (Flt). \emph{Monotonicity} is the share of steps that move backwards in the VLM's judgment, in LPIPS or in CD ($\mathcal{V}_{\text{VQA}}$, $\mathcal{V}_{\text{LP}}$, $\mathcal{V}_{\text{CD}}$), and Path is the total CD travelled relative to CD($\src$,$\tgt$). \emph{Uniformity} is the coefficient of variation (CV) of the steps between consecutive frames, together with the largest step as a share of the total (CV$_{\text{max}}$), and Drift is the CD of each frame where $\src$ and $\tgt$ agree.
For the editor, after aligning the preserved surface, \emph{edit fidelity} compares the result with the edited image inside the region $E$ where it differs from the render of $\src$, using the VLM (VQA$_{\text{edit}}$, and VQA$_{\text{clay}}$ on untextured renders), LPIPS$_E$, the silhouette IoU$_E$ and the agreement $\delta_E$ with the image's monocular depth~\cite{depthanything2}. \emph{Identity preservation} compares it with $\src$ elsewhere, using the VLM (VQA$_{\text{pres}}$, VQA$_{\text{col}}$), LPIPS$_{\text{pres}}$, the Chamfer distance and the normal consistency. The supplementary material gives the exact definitions.

\section{Experiments}
\label{sec:experiments}
We first evaluate our sliders on our benchmark and then our image-guided editor on both our benchmark and BenchUp~\cite{gat2026shapeup}. We then show that our sliders can combine several text instructions without any training and that our method is not tied to TRELLIS. Implementation details and further analysis are given in the supplementary material.

\vspace{-4mm}
\paragraph{3D sliders quantitative results.}
\cref{tab:sliderbenchmark_fixed} compares our proposed slider with state-of-the-art morphing methods and with a perceptual image slider (UniSlider~\citep{serrano2026unislider}) lifted to 3D, on all of our benchmark samples. Every method moves between the same $\src$ and $\tgt$, produced by our editor (see \cref{tab:imagecondition3d_fixed} for its evaluation). All frames are rendered from eight views that are the same for every asset and were not used to place our stops, so uniformity is not measured on the tuning data.

Our slider is better at uniformity, endpoint fidelity and monotonicity, with no loss in frame quality. It has the lowest CV$_{\text{LP}}$, even though the stops are placed with a different metric and on different views. Unlike the other methods, which regenerate all the assets including the endpoints, our method reproduces them by construction (\textit{Gap}). It also moves backwards the least ($\mathcal{V}_{\text{VQA}}$, $\mathcal{V}_{\text{LP}}$) and has the highest probability of well-formed assets (\textit{Clean}). UniSlider lifted frame by frame is competitive, but since each lift is independent, it moves backwards more often than the native 3D methods. Its 2D slider can fail, especially in shape edits, and the independent lifts can be inconsistent, which shows the benefit of working natively in 3D.

\vspace{-5mm}
\paragraph{User study.} We asked 20 participants which slider was better overall ($\bigstar$) and which one was more uniform ($\equiv$). Our method wins on both questions by at least 25 percentage points. Interestingly, observers prefer UniSlider with lifting over the other native 3D methods, especially for uniformity. The supplementary material describes the protocol.

\paragraph{Sliders qualitative results.} \cref{fig:qualitative_pyramid} illustrates these differences. To turn the pyramid into the Colosseum, MorphAny3D keeps the pyramid for most of the slider and then jumps directly to the Colosseum, and SemanticSlider3D breaks the pyramid apart under its floating top before making a similar jump. Ours replaces the steps with tiers of arches at a steady pace and at a constant scale. \cref{fig:motivation} shows another failure case of both methods when adding potion bottles to a shelf, which our method adds at an even pace, and \cref{fig:teaser} shows the same behavior across appearance, shape and identity edits. The supplementary material shows more examples.

Our method can also chain several edits, which lets the user shape the path of the slider and not only its end. Each edit is applied to the result of the previous one, and our morph joins every pair of consecutive assets. Because the morph reproduces its endpoints exactly, consecutive segments meet without any jump. In \cref{fig:concatenating}, a single instruction such as ``Make it autumn'' would take the sapling straight to orange foliage, whereas chaining ``Let it grow'' and ``Make it autumn'' first grows a green tree and then changes its leaves.

\paragraph{Image-guided 3D editing.} Our slider needs an edited asset as its endpoint at maximum strength, which we obtain with the training-free image-guided editor of \cref{sec:editing}. \cref{tab:imagecondition3d_fixed} evaluates this editor on our benchmark and on BenchUp~\cite{gat2026shapeup} (see \cref{fig:editing_benchup}).

On our benchmark, our editor achieves the best edit fidelity in every metric, for both appearance and geometry. It also obtains the best VLM scores for appearance preservation. For LPIPS$_{\text{pres}}$ and geometry preservation, it is the second-best. Nano3D and VoxHammer preserve the input better largely because they change it less, as their much lower VQA$_{\text{edit}}$ and VQA$_{\text{clay}}$ show. The unedited source makes this trade-off clear, since it scores perfectly on preservation without applying any edit. On BenchUp, we follow the original evaluation setup, which measures CLIP and DINO similarities and the CLIP edit direction at the conditioning view and on the occluded views. Our editor obtains the best or second-best result in all five metrics, while ShapeUP, which is trained on BenchUp, generalizes poorly to our benchmark.

Editing through an image editor also gives our method capabilities that a 3D editor does not have by itself. An image editor can take a reference image, so the user can specify a material (top) or an object to add (bottom) by showing it (\cref{fig:editing_benchup}). Our method inherits this without any change, as well as any future improvement in image editing. ShapeUP receives the same edited images, but it changes the rest of the asset and loses details of the input.

\begin{figure}
    \centering
    \includegraphics[width=\linewidth]{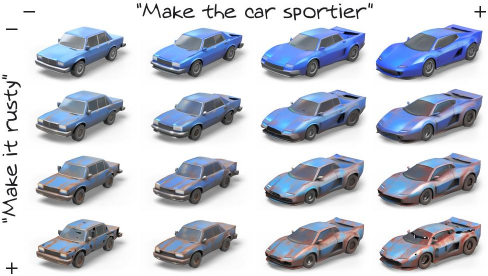}
    \caption{\textbf{2D slider.} Our slider combines two instructions without any training. The input asset is at the top left. Only the top-right and bottom-left assets come from our editor, every other asset, including the bottom-right one, is a single generation of our slider anchored on these three assets.}
    \vspace{-2mm}
    \label{fig:2dgrid}
\end{figure}

\begin{figure}[t]
   \centering
   \includegraphics[width=\linewidth]{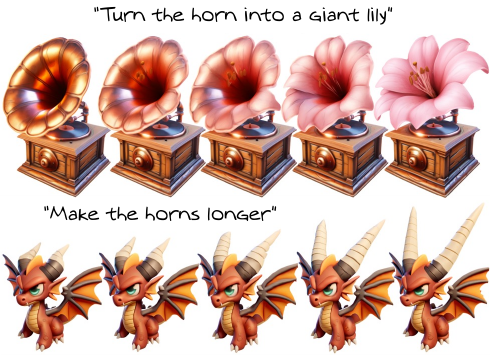}
   \vspace{-4mm}
   \caption{\textbf{Our slider on Idol~\cite{canada2026idol}.} Idol has no voxel grid and decodes its latent tokens directly to Gaussians, yet our endpoint-anchored attention and perceptually uniform stops carry over unchanged. Each row goes from the input asset (left) to the edited asset (right).}
   \vspace{-4mm}
   \label{fig:idol}
\end{figure}

\paragraph{Multi-instruction sliders.}Because each asset of our slider is generated independently from its anchors, the slider can also combine several instructions in a single generation, without any training. Given the input asset $\src$ and the assets $\tgt_1$ and $\tgt_2$ that our editor produces for two instructions, each asset $\mathcal{S}(s_1, s_2)$ of a 2D slider is one anchored generation with three anchors instead of two. The starting latent, the cross-attention and the endpoint-anchored attention combine $\src$, $\tgt_1$ and $\tgt_2$ with weights $1 - s_1 - s_2$, $s_1$ and $s_2$, and the pull towards the anchors reproduces $\src$, $\tgt_1$ and $\tgt_2$ exactly.
Along each edge, the 2D slider reduces to our 1D slider and uses its perceptually uniform stops, while the opposite corner, which no editor produces, extrapolates both edits. Since TRELLIS generates shape and appearance in separate stages, the shape changes of the two edits add up in the first stage, whereas in the second stage the second edit partly takes over the colors of the first, as an absolute recolor such as rust cannot be added on top of another.
\cref{fig:2dgrid} makes a car sportier along one axis and rusty along the other. Moving right, the sedan turns into a sports car, moving down, rust spreads over its paint, and the bottom-right car shows both edits although it was never edited directly.

\vspace{-3mm}
\paragraph{Beyond TRELLIS.}
Our sliders are not specific to TRELLIS, which we use as backbone for a controlled comparison. They only require access to the self- and cross-attention keys and values of both endpoints and a fixed noise initialization, which most recent 3D generators provide. \cref{tab:backbones} ports them to TRELLIS.2~\cite{xiang2025trellis2}, which replaces the SLat with a more compact latent with separate shape and material latents, and to Idol~\cite{canada2026idol}, a 0.66B DiT that generates 3D Gaussians from an unordered set of latent tokens, without any voxel grid. As Idol injects the image through joint attention, we run two image streams with blended attention, apply endpoint-anchored attention to the latent tokens, and start every frame from the shared noise, since a partially noised blend of the endpoints leaves artifacts. On all three backbones, our slider beats MorphAny3D on every metric, with zero endpoint gap and the most uniform steps, and on Idol it also has far fewer broken frames than a latent lerp.

\begin{table}[t]
\centering
\footnotesize
\caption{\textbf{Our slider on other 3D generators.} Metrics are computed on renders (appearance). Best result per backbone in bold.}
\vspace{-1mm}
\setlength{\tabcolsep}{1.9pt}
\begin{tabular}{ll cccccc}
\toprule
\textbf{Backbone} & \textbf{Method} & Gap$\downarrow$ & Clean$\uparrow$ & Brk\%$\downarrow$ & $\mathcal{V}_{\text{LP}}\!\downarrow$ & CV$_{\text{LP}}\!\downarrow$ \\
\midrule
\multirow{2}{*}{TRELLIS~\cite{xiang2025trellis}} & MorphAny3D & 0.148 & 0.904 & 4.2 & 0.070 & 0.908 \\
& \textbf{Ours} & \textbf{0.000} & \textbf{0.925} & \textbf{4.0} & \textbf{0.014} & \textbf{0.495} \\
\midrule
\multirow{2}{*}{TRELLIS.2~\cite{xiang2025trellis2}} & MorphAny3D & 0.089 & 0.743 & 21.4 & 0.094 & 0.884 \\
 & \textbf{Ours} & \textbf{0.000} & \textbf{0.938} & \textbf{15.2} & \textbf{0.084} & \textbf{0.565} \\
\midrule
\multirow{3}{*}{Idol~\cite{canada2026idol}} & Latent lerp & \textbf{0.000} & 0.777 & 19.0 & \textbf{0.010} & 0.569 \\
& MorphAny3D & 0.158 & 0.463 & 54.2 & 0.173 & 1.428 \\
 & \textbf{Ours} & \textbf{0.000} & \textbf{0.898} & \textbf{4.8} & \textbf{0.010} & \textbf{0.333} \\
\bottomrule
\end{tabular}
\vspace{-4mm}
\label{tab:backbones}
\end{table}
\vspace{-3mm}
\paragraph{Slider ablation study.} The bottom rows of \cref{tab:sliderbenchmark_fixed} add our components one at a time. Anchoring attention to the endpoints instead of the previous frame avoids accumulating errors along the sequence. Initializing from the blended endpoint latents brings most of the gain in quality and monotonicity and keeps the unedited regions static. The perceptual stops (Ours row) leave quality almost unchanged and account for the improvement in uniformity.

\vspace{-2mm}
\paragraph{Execution time.} On an RTX 3090, our editor takes a median of 30\,s, and a nine-stop slider 240\,s, against 351\,s for Interp3D, 404\,s for MorphAny3D and 445\,s for SemanticSlider3D. The baselines generate every frame from pure noise, whereas ours starts from a partially noised blend, which skips more than half of the denoising.

\section{Conclusion}
We introduced perceptually uniform sliders for 3D editing, a training-free method that turns a 3D asset and a text instruction into a continuous sequence of edits in which equal slider steps produce equal perceived change. Its key idea is to anchor generation to the input and the edited endpoint, so that only the edited regions change. An image-guided editor produces the maximum-strength endpoint, and an endpoint-anchored morph generates each intermediate asset independently, which allows perceptually uniform stops, chained and multi-instruction sliders, and other 3D backbones. We hope this work, together with our benchmark, establishes edit strength as a meaningful quantity in 3D generation.

\vspace{-3mm}
\paragraph{Limitations.} Our method has three main limitations. First, every slider depends on the initial image edit, so any error in that edit carries over to the slider. Second, the slider stops are placed using a perceptual distance measured on a ring of rendered views, which does not guarantee uniformity in regions these views do not show, although any reliable 3D perceptual metric could directly replace it since our method is training-free. Third, when an edit changes most of the object, the region where the two endpoints differ covers nearly all of it, so there is little left to anchor and the morph behaves like a global interpolation. A 3D editing model trained to be controllable by design is a promising direction to overcome these limits.

\section*{LLM usage statement}
The authors used Codex (OpenAI) and Claude (Anthropic) to assist with grammar correction, rewriting, and coding. The authors take full responsibility for the contents of this paper.

{
    \small
    \bibliographystyle{ieeenat_fullname}
    \bibliography{main}
}

\end{document}